\documentclass[aps,prl,reprint,floatfix,longbibliography,superscriptaddress,amsmath,amssymb]{revtex4-2}
\usepackage{graphicx,booktabs,capt-of}
\usepackage{subfiles}
\usepackage{physics}
\newif\ifPAMCombined
\graphicspath{{./}}
\usepackage{bm}
\usepackage{microtype}
\usepackage{hyperref}
\hypersetup{hidelinks}

\makeatletter
\newcount\PAMCitationIndex
\newcommand{\PAMRegisterSMCitations}{%
  \PAMCitationIndex=0
  \@for\PAMCitationKey:=\PAMReferenceOrder\do{%
    \advance\PAMCitationIndex by 1
    \edef\PAMNext{\noexpand\bibcite{\PAMCitationKey}%
      {{\the\PAMCitationIndex}{}{{}}{{}}}}%
    \PAMNext}}

\newcommand{\alg}[1]{\begin{align}#1\end{align}}

\makeatother

\begin{document}
\title{
Quantum geometry encoded in phonon angular momentum
}
\author{Yunoh Goh}
\affiliation{Department of Physics, Soongsil University, Seoul 06978, Korea}
\author{Taekoo Oh}
\email[Contact author: ]{taekoo.oh@ssu.ac.kr}
\affiliation{Department of Physics, Soongsil University, Seoul 06978, Korea}
\affiliation{Origin of Matter and Evolution of Galaxies (OMEG) Institute, Soongsil University, Seoul 06978, Korea}

\begin{abstract}
How is the rotation of ions in real space related to the quantum geometry of phonon bands in momentum space?
We find a universal relation between them by considering an isolated linear crossing of phonon bands at which weak breaking of combined inversion and time-reversal ($PT$) symmetry opens a gap.
For modes with nonzero rotational overlap, the shape of a single phonon angular momentum peak determines the quantum metric at the gap center, and the Berry curvature is proportional to the cube of the angular momentum.
The cubic relation allows us to reconstruct the curvature magnitude near the crossing from angular momentum alone.
Moreover, the area enclosed by the half-maximum contour determines the peak magnitude of the Berry curvature.
We test these predictions in a breathing square lattice model.
This work offers a way to estimate quantum geometry from momentum-resolved phonon angular momentum.
\end{abstract}
\maketitle
\setlength{\abovedisplayskip}{6pt plus 2pt minus 2pt}
\setlength{\belowdisplayskip}{6pt plus 2pt minus 2pt}

{\it Introduction|}
In axial phonons, the rotation of ions about their equilibrium positions gives rise to phonon angular momentum (PAM)~\cite{ZhangNiu2014,JuraschekChiralPhonons2025}.
This rotation has attracted interest for its spectroscopic signatures and its role in the transport of angular momentum and heat.
In tellurium, for example, x-ray scattering measurements combined with lattice modeling reveal circular ionic motion~\cite{Sun2026}.
A temperature gradient can create a population imbalance between modes with opposite PAM, producing a net PAM detectable through mechanical torque~\cite{Hamada2018,Zhang2025Torque}.
It can also drive a transverse PAM current even in centrosymmetric crystals~\cite{ParkYang2020,BustamanteLopez2026}.
In a magnetic field, coupling of PAM to scalar spin chirality~\cite{OhNagaosa2025} or orbital magnetization~\cite{oh2025thermal} can generate a transverse heat current in insulators through phonon skew scattering.

PAM characterizes ionic rotation at a given wave vector, whereas phonon quantum geometry (PQG) describes how the ionic displacement pattern varies with crystal momentum.
The phonon Berry curvature (PBC) governs the anomalous velocity of phonon wave packets~\cite{Xiao2010,LiuXuDuan2018} and contributes to the intrinsic phonon Hall conductivity~\cite{ZhangRenWangLi2010,QinZhouShi2012}.
The phonon quantum metric (PQM) quantifies changes in mode polarization between neighboring wave vectors~\cite{ProvostVallee1980,MeraOzawa2021}.

A central theme is to probe the quantum geometry of phonon bands, as has been done for electronic bands~\cite{Kang2025QGT,Kim2025Metric}.
In exciton-polariton systems, the full polarization texture yields both the metric and the Berry curvature~\cite{Bleu2018,Gianfrate2020}.
Inelastic scattering has revealed how phonon eigenvectors evolve near band crossings in BaPtGe, MnSi, and graphite~\cite{LiBaPtGe2021,Jin2022,Andriushin2023}.
However, probing PQG is particularly challenging because PQG inferred from scattering intensities generally depends on how the probe couples to the modes~\cite{HuangFang2026}.
Although scattering intensities measured in several Brillouin zones can be used to probe PQG~\cite{Wu2026}, we still need more practical methods.

Can the momentum dependence of PAM alone reveal the local quantum geometry of a phonon band?
Previous studies offer some clues.
PAM and PBC coexist in moir\'e superlattices and in graphene with adsorbates~\cite{Suri2021,Chen2024}.
In a honeycomb lattice model, the PBC peaks where an optical mode changes from circular to linear polarization~\cite{Saparov2022}.
In monolayer SnS, ferroelectric switching reverses both the circular polarization and the Berry curvature of hybridized phonon modes~\cite{ImKimJin2022}.
For long-wavelength phonons in a model of Dirac materials, both the induced PAM~\cite{Hu2021} and the PBC~\cite{GhoshParlakGarate2025} are proportional to the electronic valley Chern number.
In a square-octagon lattice with broken time-reversal symmetry, regions of large PBC magnitude tend to exhibit stronger circular polarization~\cite{KiranTaraphder2026}.
Nevertheless, these studies leave open the question of when a single PAM profile determines the local PQG.

In this Letter, therefore, we study a universal relation between PAM and PQG when weak breaking of a combined inversion-time-reversal ($PT$) symmetry opens a gap at an isolated linear crossing.
The PBC scales as the cube of the PAM, provided that the two modes have nonzero rotational overlap.
The shape of the normalized PAM peak determines the PQM at the gap center, which fixes the magnitude of the cubic prefactor.
Furthermore, the area of a half-maximum contour around the PAM peak can be used to estimate the PBC at the peak.
We test both predictions at all avoided crossings in a breathing square lattice model.
These results suggest a practical way to extract the PQM and PBC magnitude from momentum-resolved PAM alone.

{\it Phonon angular momentum and quantum geometry|}
The PAM operator $\mathbf J$ is defined by~\cite{ZhangNiu2014,Hamada2018,Streib2021}
\[
 \langle s\beta|\mathbf J|s'\gamma\rangle
 =-i\hbar\,\delta_{ss'}(\hat{\mathbf e}_\beta\times\hat{\mathbf e}_\gamma).
\]
Here, $|s\beta\rangle$ denotes a mass-weighted displacement of ion $s$ along the Cartesian unit vector $\hat{\mathbf e}_\beta$.
Let $|u\rangle=|u_n(\mathbf k)\rangle$ be a normalized eigenvector of the mass-weighted dynamical matrix for a nondegenerate band $n$ at wave vector $\mathbf k$.
With angular frequency $\omega_n$ and time dependence $e^{-i\omega_n t}$, the PAM per phonon is
\[
 \boldsymbol{\ell}_n(\mathbf k)=\langle u|\mathbf J|u\rangle
 =-i\hbar\sum_s\mathbf u_{ns}^*\times\mathbf u_{ns},
\]
where $\mathbf u_{ns}$ is the complex polarization vector of ion $s$.

Meanwhile, the eigenvector $|u\rangle$ defines the quantum geometric
tensor~\cite{ProvostVallee1980,Xiao2010,MeraOzawa2021}
\[
 \mathcal Q_{ij}=\langle\partial_i u|
 (1-|u\rangle\langle u|)|\partial_j u\rangle,
 \qquad \partial_i=\partial/\partial k_i.
\]
The PQM $g_{ij}=\operatorname{Re}\mathcal Q_{ij}$ measures the loss of squared overlap between nearby states of the same band.
The PBC $\Omega^z=-2\operatorname{Im}\mathcal Q_{xy}$ is the Berry phase per unit area enclosed by an infinitesimal loop in momentum space.

Under crystal point-group operations, PAM~\cite{Coh2023,YangChiralCatalogue2026} and PBC~\cite{Xiao2010} transform as axial vectors, whereas the PQM transforms as a symmetric rank-two tensor.
Spatial inversion ($P$) and time reversal ($T$) both map $\mathbf k$ to $-\mathbf k$.
If $P$ is a symmetry, all three quantities are even in $\mathbf k$.
If $T$ is a symmetry, PAM and PBC are odd in $\mathbf k$, whereas the PQM is even, since $T$ reverses ionic rotation and takes $\mathcal Q_{ij}$ to its complex conjugate.
The combined operation $PT$ leaves $\mathbf k$ unchanged.
Thus, $PT$ symmetry forces PAM and PBC to vanish for each nondegenerate mode while allowing a finite PQM.
At the degeneracy, the eigenvectors are not unique, so individual PAM values can depend on the basis and the single-band PBC is undefined. 
However, $PT$ symmetry still forces the PAM operator and the non-Abelian Berry curvature of the pair to be traceless.

{\it PAM and PQG near an avoided crossing|}
Consider two phonon bands that cross linearly at $\mathbf k_0$ in a two-dimensional $PT$-symmetric crystal and are separated from the other bands.
We restrict the Hermitian dynamical matrix to the fixed two-mode subspace $\mathcal S$ at $\mathbf k_0$.
Since $(PT)^2=1$, we can choose an orthonormal basis in which $PT$ acts as complex conjugation~\cite{Ahn2019}.
With $\mathbf q_0=\mathbf k-\mathbf k_0$, the resulting real matrix takes the form
\begin{equation}
 D_{\rm PT}(\mathbf q_0) = d_0(\mathbf q_0)I_2+d_x(\mathbf q_0)\sigma_x+d_z(\mathbf q_0)\sigma_z.
 \label{eq:local_matrix}
\end{equation}
Here, $I_2$ is the identity, $\sigma_i$ are Pauli matrices, and $d_0\geq 0$ is the mean squared frequency.

By a linear crossing, we mean that $d_x$ and $d_z$ in $D_{\rm PT}$ are independent linear functions of $\mathbf q_0$ to leading order.
In this case, the squared frequencies $\omega_\pm^2$ split linearly.
When the crossing is at $\omega_* = \sqrt{d_0}>0$, $\omega_\pm$ also split linearly, rescaled by $1/(2\omega_*)$ to leading order.
This excludes the acoustic degeneracy at $\Gamma$, where the acoustic modes cross at zero energy because they are Goldstone bosons. 
Here,  $d_x$, $d_z$ are quadratic, $d_0=0$, and $PT$ symmetry breaking does not open a gap.
Also, a loop around the linear crossing gives a Berry phase of $\pi$~\cite{Ahn2019}, compared with zero around $\Gamma$ for isotropic acoustic modes (see Sec.~S1).

Weak $PT$ symmetry breaking allows an imaginary coupling $m\sigma_y$. We measure $\mathbf q=\mathbf k-\mathbf k_c$ from the minimum-gap point $\mathbf k_c$, absorbing any shift of the crossing into this origin. To leading order, $d_x$ and $d_z$ are linear in $\mathbf q$ and $m$ is constant, giving the two-mode model
\alg{
D_{\text{eff}}(\mathbf{q}) = d_0(\mathbf{q})I_2+d_x(\mathbf{q})\sigma_x+m \sigma_y + d_z(\mathbf{q})\sigma_z.
 \label{eq:2}
}
Since $J_z$ is odd under $PT$, its projection is purely imaginary and Hermitian in this basis.
Then, we can choose the projected $J_z$ operator to be $\ell_{\max}\sigma_y$, where $\ell_{\max}\leq\hbar$ is the largest attainable $|\ell^z|$ in $\mathcal S$.
The squared frequencies $\omega_\pm^2=d_0\pm\Delta$, with $\Delta=(d_x^2+m^2+d_z^2)^{1/2}$, have a minimum splitting of $2|m|$. For $\chi=(\nabla_{\mathbf k}d_x\times\nabla_{\mathbf k}d_z)_z$, the upper and lower bands satisfy (see Sec.~S1 of the Supplemental Materials (SM)~\cite{SupplementalMaterial})
\begin{equation}
 \ell_\pm^z=\pm\ell_{\max}\frac{m}{\Delta},\qquad
 \Omega_\pm^z=\pm\frac{m\chi}{2\Delta^3}.
 \label{eq:3}
\end{equation}
For $m,\ell_{\max}\ne0$, eliminating $\Delta$ from Eq.~\eqref{eq:3} gives the local cubic relation between PAM and PBC,
\begin{equation}
 \Omega_\pm^z(\mathbf q)=\frac{\chi}{2m^2}
 \left[\frac{\ell_\pm^z(\mathbf q)}{\ell_{\max}}\right]^3.
 \label{eq:4}
\end{equation}
The gap and the slopes of $d_x$ and $d_z$ set the scale, and the sign of $\chi$ fixes the relative sign of PAM and PBC.

\begin{figure}[!t]
 \centering
 \includegraphics[width=\columnwidth]{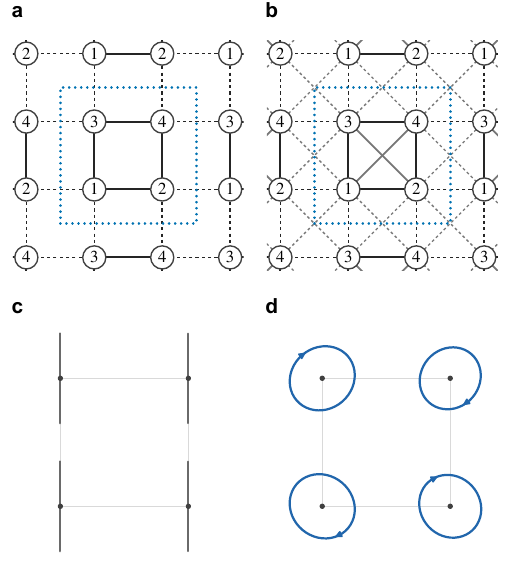}
 \caption{
{\bf The square lattice and ionic motion.}
(a,b) Breathing square lattice without ($\eta=0$) and with ($\eta=1$) diagonal bonds.
Solid and dashed lines denote intracell and intercell bonds, respectively. The blue dotted square marks the unit cell.
(c,d) Ionic trajectories for the same mode (band 5) at $\delta=10^{-3}$ with fixed momentum and displacement scale. The four ions oscillate along $y$ with zero PAM in (c) and rotate clockwise with negative PAM in (d).
}
\label{fig:lattice-orbits}
\end{figure}

At the gap center, $d_x=d_z=0$ and $\Delta=|m|$, so $|\ell^z|=\ell_{\max}$.
Away from the center, $|\ell^z|$ and $|\Omega^z|$ fall off as $\Delta^{-1}$ and $\Delta^{-3}$, respectively.
Thus, the PAM peak is broader than the PBC peak.
Equation~\eqref{eq:3} allows finite PBC even when $\ell_{\max}=0$, but a finite PAM requires the rotational overlap between two modes at the crossing, $\ell_{\max}/\hbar\neq0$.

For $\ell_{\max}>0$, define $p(\mathbf q)=|\ell^z(\mathbf q)|/\ell_{\max}$ for either band.
At the gap center, the mode is an eigenstate of the projected PAM operator, with $p(\mathbf 0)=1$.
Away from the gap center, the mode acquires a component with the opposite PAM, so both $p$ and the squared overlap with the state at the gap center decrease.
This fact gives the PQM at the peak (Sec.~S1 of the SM~\cite{SupplementalMaterial}),
\begin{equation}
 g_{ij}(\mathbf 0)=-\frac14
 \left.\frac{\partial^2 p}{\partial q_i\partial q_j}\right|_{\mathbf q=\mathbf 0}.
 \label{eq:pam_metric}
\end{equation}
A sharper peak along a given direction corresponds to a larger quantum metric in that direction.
For a two-mode model in two dimensions, $|\Omega^z|=2\sqrt{\det g}$~\cite{MeraOzawa2021}.
This identity at the gap center fixes the magnitude of the prefactor $\chi/2m^2$ in Eq.~\eqref{eq:4}.
Thus, from Eq.~\eqref{eq:2}, we obtain
\begin{equation}
 |\Omega^z(\mathbf q)|=2\sqrt{\det g(\mathbf 0)}\,p^3(\mathbf q).
 \label{eq:geometric_cubic}
\end{equation}
The PAM profile determines the PBC magnitude without independent measurements of the gap or slopes.

\begin{figure}[!t]
 \centering
 \includegraphics[width=\columnwidth]{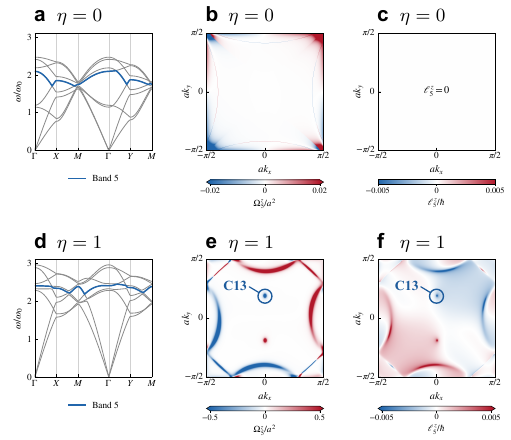}
 \caption{{\bf PBC and PAM in the square lattice model.}
 (a--c) $\eta=0$. (d--f) $\eta=1$. Both rows use $\delta=10^{-3}$.
 (a,d) Phonon dispersions with band 5 in blue.
 (b,e) PBC and (c,f) PAM of band 5. The PBC color scales differ between rows. Colors saturate at the scale limits.
 Circles in (e,f) mark C13, where bands 5 and 6 cross at $\delta=0$ (see Fig.~\ref{fig:cubic-validation}).
 }
 \label{fig:pam-pbc-on}
\end{figure}

{\it Demonstration in a breathing square lattice model|}
To illustrate the prediction above, we consider the breathing square lattice model shown in Figs.~\ref{fig:lattice-orbits}(a,b).
Four ions of mass $M$ form a square of side $a$ in a unit cell of period $2a$.
We use the unmodulated intracell longitudinal force constant along $x$, $\kappa_0$, as the unit of force constant and $\omega_0=\sqrt{\kappa_0/M}$ as the unit of frequency.
At $\delta=0$, the intracell and intercell longitudinal force constants $(\kappa_L,\kappa_L')$ of nearest-neighbor (NN) bonds are $(1.00,1.20)$ along $x$ and $(1.10,1.30)$ along $y$ in units of $\kappa_0$.
The dimensionless modulation $\delta$ breaks inversion symmetry by multiplying the intracell and intercell force constants of NN bond family $f$ by $1+\alpha_f\delta$ and $1+\alpha_f\delta/2$, respectively.
Here, $\alpha_f=+1$ for the bottom and right bonds and $-1$ for the top and left bonds.

Diagonal next-nearest-neighbor (NNN) bonds couple the $x$ and $y$ displacements [Fig.~\ref{fig:lattice-orbits}(b)].
In the same units, $(\kappa_L,\kappa_L')$ is $(0.65,0.75)$ for the 1--4 pair and $(0.70,0.85)$ for the 2--3 pair.
For every bond, the transverse force constant is $30~\%$ of its longitudinal counterpart.
The full $8\times8$ dynamical matrix is $D_{\rm tot}(\mathbf k;\delta,\eta)=D_{\rm NN}(\mathbf k;\delta)+\eta D_{\rm NNN}(\mathbf k)$, where $\eta$ controls the strength of the diagonal bonds (Sec.~S2 of the SM~\cite{SupplementalMaterial}).
\nocite{SimonRudner2020,LuSrivastava2018,FukuiHatsugaiSuzuki2005}

\begin{figure}[!t]
 \centering
 \includegraphics[width=\columnwidth]{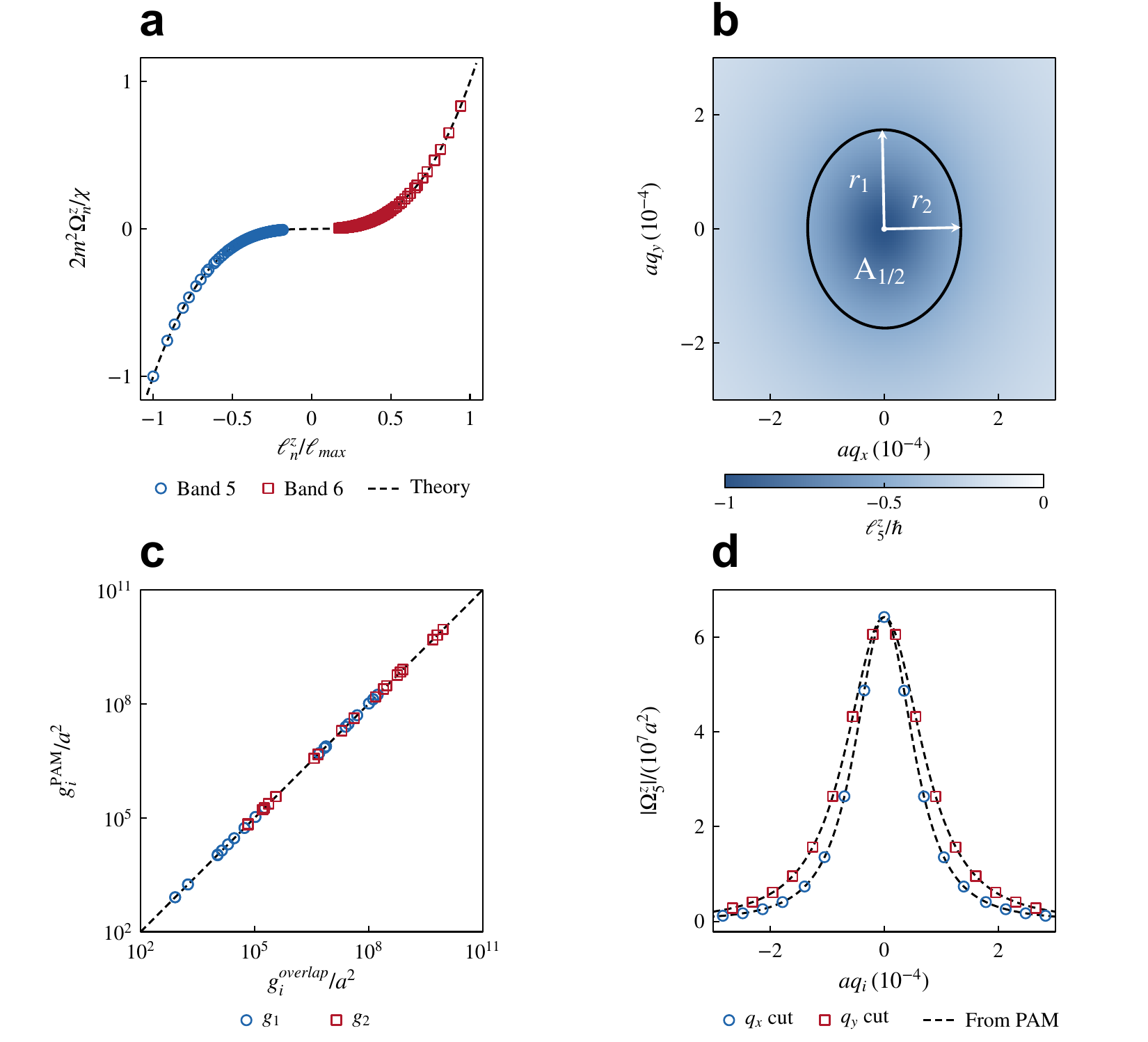}
 \caption{{\bf Quantum geometry obtained from PAM.}
 (a) Scaled PBC $2m^2\Omega_n^z/\chi$ versus normalized PAM $\ell_n^z/\ell_{\max}$ for bands 5 and 6 near C13. The dashed curve shows the cubic relation in Eq.~\eqref{eq:4}.
 (b) PAM $\ell_5^z/\hbar$ near C13, with $\mathbf q$ measured from the peak of $|\ell_5^z|$. The black contour at half the maximum of $|\ell_5^z|$ encloses area $A_{1/2}$.
 Arrows show the semiaxes $r_1,r_2$ inferred from the PQM.
 (c) PQM eigenvalues $g_1\leq g_2$ from PAM (vertical axis) and eigenstate overlaps (horizontal axis) for both bands at all 18 crossings. The dashed line marks equality.
 (d) $|\Omega_5^z|$ along $q_x$ and $q_y$ through the peak in (b). Symbols show the direct calculation for the square lattice model. Dashed curves show the reconstruction from PAM using Eq.~\eqref{eq:geometric_cubic}.
 All panels use $\eta=1$ and $\delta=10^{-3}$.}
 \label{fig:cubic-validation}
\end{figure}

At $\eta=0$, inversion breaking allows finite PBC even though PAM vanishes [Figs.~\ref{fig:lattice-orbits}(c) and \ref{fig:pam-pbc-on}(a--c)].
Grouping the displacements by Cartesian direction gives $D_{\rm NN}=D_x\oplus D_y$.
Each nondegenerate mode is polarized along a single axis, so no ion rotates.
The relative amplitudes and phases of different ions can still vary with momentum and produce finite PBC.

For $\eta\ne0$, diagonal bonds allow the $x$ and $y$ displacements of an ion to acquire the relative phase needed for rotation~\cite{ZhangNiu2014}.
Figures~\ref{fig:lattice-orbits}(c,d) show how the linear oscillations at $\eta=0$ become nearly circular at $\eta=1$ for the same mode at fixed momentum.
All four ions rotate in the same direction, so their contributions to PAM add.
Both PAM and PBC are finite over extended regions of the Brillouin zone [Figs.~\ref{fig:pam-pbc-on}(d--f)].

At $\eta=1$ and $\delta=0$, we identify 18 finite-frequency linear crossings, labeled C1--C18, counting each time-reversed pair once (Sec.~S3 of the SM~\cite{SupplementalMaterial}).
All 18 develop gaps for $\delta=10^{-3}$.
We illustrate the relation between PAM and PBC at C13, where bands 5 and 6 cross at $\delta=0$ [Figs.~\ref{fig:pam-pbc-on}(e,f)].
The scaled results for both bands follow the cubic relation in Eq.~\eqref{eq:4} [Fig.~\ref{fig:cubic-validation}(a)].

Equation~\eqref{eq:pam_metric} relates the PQM to how sharply the normalized PAM decreases away from its peak in each direction.
In the two-mode model, $|\ell_n^z|$ reaches $\ell_{\max}$ at the minimum-gap point $\mathbf k_c$.
In the square lattice model, however, the peak position $\mathbf k_{p,n}$ can deviate slightly from $\mathbf k_c$, and mixing with other bands can modify the peak shape.
Thus, for each band, we measure momentum from its own peak, $\mathbf q=\mathbf k-\mathbf k_{p,n}$, and normalize the PAM by its peak value, $\tilde p=|\ell_n^z|/|\ell_n^z|_{\rm peak}$, which reduces to $p$ in the two-mode model.
For band 5 at C13, the PAM decreases more sharply along $q_x$ than along $q_y$ [Fig.~\ref{fig:cubic-validation}(b)].
Applying Eq.~\eqref{eq:pam_metric} to $\tilde p$ then predicts $g_{xx}>g_{yy}$, indicating that the phonon polarization changes more rapidly along $q_x$.

To test this prediction, we independently calculate the PQM from the overlap between the phonon eigenstate at the PAM peak and those at nearby momenta in the same band (Sec.~S4 of the SM~\cite{SupplementalMaterial}).
For band 5 at C13, both methods yield $g_{xx}=4.16\times10^7\,a^2$ and $g_{yy}=2.48\times10^7\,a^2$ to three significant figures.
We extend this comparison to both bands at all 18 crossings by comparing the two eigenvalues $g_1\leq g_2$ of each PQM tensor [Fig.~\ref{fig:cubic-validation}(c)].
Two methods give almost identical results; the largest relative difference between them is $3.05~\%$, found for $g_1$ of band 6 at C18.

We next reconstruct $|\Omega_n^z|$ from PAM alone using Eq.~\eqref{eq:geometric_cubic}.
The PQM inferred from the peak sets the magnitude at $\mathbf q=\mathbf 0$, and $\tilde p^3$ gives the momentum dependence.
For band 5 at C13, the reconstruction agrees with the direct calculation along both $q_x$ and $q_y$ without fitting [Fig.~\ref{fig:cubic-validation}(d)].

{\it Discussion|}
We can also obtain the peak PBC magnitude from a single PAM contour without taking derivatives.
For the two-mode model with constant $m\ne0$ and $\ell_{\max}>0$, $p^{-2}=1+4\mathbf q^Tg(\mathbf 0)\mathbf q$.
The contour $p=1/2$ is an ellipse with semiaxes $r_i=\sqrt{3/(4g_i)}$ along the eigenvectors of the PQM [Fig.~\ref{fig:cubic-validation}(b)].
Its orientation and semiaxes determine the full metric, while its area $A_{1/2}=\pi r_1r_2$ fixes $\det g(\mathbf 0)$.
Equation~\eqref{eq:geometric_cubic} then gives (see Sec.~S5 of the SM~\cite{SupplementalMaterial})
\begin{equation}
 A_{1/2}\,|\Omega^z(\mathbf 0)|=\frac{3\pi}{2}.
 \label{eq:half_area}
\end{equation}
For band 5 at C13 ($\eta=1$, $\delta=10^{-3}$), multiplying the area inside the $\tilde p=1/2$ contour by $|\Omega_5^z(\mathbf k_{p,5})|$ gives $4.713$, close to $3\pi/2$.
As $|\delta|$ decreases, the gap narrows and both semiaxes shrink in proportion to $|\delta|$.
Since $A_{1/2}\propto\delta^2$ and the peak PBC magnitude scales as $|\delta|^{-2}$, their product remains constant to leading order.
However, the peak PAM magnitude remains close to $\ell_{\max}$ despite the narrowing gap.

To relate $\ell_{\max}$ to the ionic displacements, we project $D_{\rm tot}$ onto the two modes at the unperturbed crossing.
In a fixed $PT$-invariant orthonormal basis $W=(|w_1\rangle,|w_2\rangle)$ at $\mathbf k_0$~\cite{Ahn2019}, the projected matrix $D_{\rm eff}=W^\dagger D_{\rm tot}W$ satisfies $D_{\rm eff}(-\delta)=D_{\rm eff}(\delta)^*$ because $PT$ reverses $\delta$.
To first order in $\mathbf k-\mathbf k_0$ and $\delta$, this gives Eq.~\eqref{eq:2} with $m\propto\delta$.
In the basis $(1x,1y,\ldots,4x,4y)$ of in-plane displacements, the PAM operator is
\[
 J_z=\hbar I_4\otimes
 \begin{pmatrix}0&-i\\ i&0\end{pmatrix}
 =i\hbar R_{\pi/2},
\]
where $I_4$ is the identity on the four ion labels and $R_{\pi/2}$ rotates each ionic displacement counterclockwise by $\pi/2$.
As shown in Sec.~S1 of the SM~\cite{SupplementalMaterial}, the $PT$-odd operator $J_z$~\cite{Coh2023} projects to
\begin{equation}
 W^\dagger J_z W=\ell_{\max}\sigma_y,\quad
 \ell_{\max}=\hbar|\langle w_2|R_{\pi/2}|w_1\rangle|.
 \label{eq:rotational_overlap}
\end{equation}
The two modes can support $|\ell^z|=\hbar$ when the rotated pattern $R_{\pi/2}\ket{w_1}$ coincides with $\ket{w_2}$ up to an overall phase.
At C13, the two patterns nearly coincide, giving $\ell_{\max}\simeq0.996\hbar$.

Our theory is more accurate when the gap narrows.
Projection determines the parameters $m$, $\chi$, and $\ell_{\max}$ in Fig.~\ref{fig:cubic-validation}(a) without fitting.
Equation~\eqref{eq:4} uses them to predict the signed PBC, whereas Eq.~\eqref{eq:geometric_cubic} gives its magnitude from PAM alone.
At all 18 crossings, both relative errors decrease approximately linearly with $|\delta|$ in regions that shrink with the gap (Fig.~S1 of the SM~\cite{SupplementalMaterial}).

Momentum-resolved circular dichroism in resonant inelastic x-ray scattering (RIXS) offers a possible route to testing our predictions.
In ferroelectric BaTiO$_3$~\cite{Grimes2026}, the dichroic contrast was measured along four momentum-transfer directions, and its angular dependence was found to follow the calculated projection of PAM along the momentum transfer.
In LiNbO$_3$~\cite{Ueda2026LiNbO3}, vanishing dichroism was observed at a momentum where transverse PAM is symmetry-allowed, highlighting the importance of the scattering geometry.
Here, the geometry sensitive to the out-of-plane PAM is recommended.
If the dichroic phonon signal is proportional to $\ell_n^z(\mathbf k)$ with a constant factor across the PAM peak, the local PQM and PBC magnitude can be extracted without the absolute values of PAM.

In summary, the shape of a single PAM peak determines the quantum metric at the gap center and the Berry curvature magnitude nearby for an isolated linear avoided crossing with nonzero rotational overlap.
Consequently, momentum-resolved measurements of ionic rotation could provide access to phonon quantum geometry and help clarify its role in heat and angular momentum transport.

\begin{acknowledgments}
{\it Acknowledgment|} T.O. was supported by the National Research Foundation of Korea (NRF)
through the Pioneer Project for Future-Oriented Convergence Technology
(Challenge Type, \mbox{RS-2024-00416976}), the Basic Science Research
Program (\mbox{RS-2026-25470523}), and the Nano \& Material Technology
Development Program (\mbox{RS-2026-25607606}), all funded by the
Ministry of Science and ICT (MSIT) of the Republic of Korea.
Y.G. and T.O. were supported by the G-LAMP Program of the National Research Foundation of Korea (NRF), funded by the Ministry of Education
(\mbox{RS-2025-25441317}).
\end{acknowledgments}

\bibliography{references}

\PAMCombinedtrue
\ifPAMCombined
  \onecolumngrid
  \clearpage
  
\onecolumngrid
\ifPAMCombined
  \renewcommand{\theHsection}{SM.\arabic{section}}
  \renewcommand{\theHequation}{SM.\arabic{equation}}
  \renewcommand{\theHfigure}{SM.\arabic{figure}}
  \renewcommand{\theHtable}{SM.\arabic{table}}
\else
  \renewcommand{\thepage}{S\arabic{page}}
  \setcounter{page}{1}
  \newcommand{\PAMReferenceOrder}{ZhangNiu2014,JuraschekChiralPhonons2025,Sun2026,Hamada2018,Zhang2025Torque,ParkYang2020,BustamanteLopez2026,OhNagaosa2025,oh2025thermal,Xiao2010,LiuXuDuan2018,ZhangRenWangLi2010,QinZhouShi2012,ProvostVallee1980,MeraOzawa2021,Kang2025QGT,Kim2025Metric,Bleu2018,Gianfrate2020,LiBaPtGe2021,Jin2022,Andriushin2023,HuangFang2026,Wu2026,Suri2021,Chen2024,Saparov2022,ImKimJin2022,Hu2021,GhoshParlakGarate2025,KiranTaraphder2026,Streib2021,Coh2023,YangChiralCatalogue2026,Ahn2019,SupplementalMaterial,SimonRudner2020,LuSrivastava2018,FukuiHatsugaiSuzuki2005,Grimes2026,Ueda2026LiNbO3}
  \PAMRegisterSMCitations
  \begin{NoHyper}
\fi
\begin{center}
{\large\bfseries Supplemental Materials for\\[0.2em]
Quantum geometry encoded in phonon angular momentum}\par
\vspace{0.3em}
Yunoh Goh$^{1}$ and Taekoo Oh$^{1,2}$\par
{\small $^1$Department of Physics, Soongsil University, Seoul 06978, Korea\\
$^2$Origin of Matter and Evolution of Galaxies (OMEG) Institute, Soongsil University, Seoul 06978, Korea}\par
\end{center}
\setcounter{secnumdepth}{1}
\renewcommand{\thesection}{S\arabic{section}}
\renewcommand{\theequation}{S\arabic{equation}}
\renewcommand{\thefigure}{S\arabic{figure}}
\renewcommand{\thetable}{S\arabic{table}}
\setcounter{section}{0}
\setcounter{equation}{0}
\setcounter{figure}{0}
\setcounter{table}{0}
\raggedbottom
\makeatletter
\@booleantrue\raggedcolumn@sw
\makeatother
\setlength{\textfloatsep}{10pt plus 2pt minus 2pt}
\setlength{\floatsep}{8pt plus 2pt minus 2pt}
\setlength{\intextsep}{8pt plus 2pt minus 2pt}
\setlength{\abovedisplayskip}{4pt plus 2pt minus 2pt}
\setlength{\belowdisplayskip}{4pt plus 2pt minus 2pt}
\setlength{\abovedisplayshortskip}{3pt plus 2pt}
\setlength{\belowdisplayshortskip}{4pt plus 2pt minus 2pt}

\section{Angular momentum and quantum geometry near an avoided crossing}
\label{sec:sm2}

\noindent\textit{Linear crossings at finite frequency.}
The eigenvalues of the dynamical matrix are squared frequencies.
Near a crossing at $\omega_*=\sqrt{d_0(\mathbf 0)}>0$, expanding their square roots in Eq.~(1) gives
\[
 \omega_\pm=\omega_*+
 \frac{d_0-\omega_*^2\pm\sqrt{d_x^2+d_z^2}}{2\omega_*}
 +\mathcal O(|\mathbf q_0|^2).
\]
Since $d_0$ shifts both branches equally to leading order, linear and quadratic splittings in $\omega^2$ remain linear and quadratic in $\omega$, respectively.
Similarly, the squared-frequency gap $2|m|$ in Eq.~(2) corresponds to a frequency splitting of approximately $|m|/\omega_*$ at $\mathbf k_c$.
Beyond leading order, the frequency splitting and the squared-frequency splitting may reach their minima at different momenta.
Since $D$ and $\sqrt{D}$ share the same eigenvectors, both descriptions yield identical PAM and PQG.

This expansion fails at zero frequency.
At $\Gamma$, the longitudinal and transverse acoustic modes of an isotropic two-dimensional medium have linear dispersions $\omega_{L,T}=c_{L,T}q$, although their dynamical matrix is quadratic.
For $\mathbf q_0=q(\cos\theta,\sin\theta)$,
\[
 (d_z,d_x)=\frac{c_L^2-c_T^2}{2}q^2
 (\cos 2\theta,\sin 2\theta).
\]
In our lattice, translational symmetry protects these acoustic zero modes even when inversion symmetry is broken (Sec.~S2).

The two crossings also differ in their Berry phases.
With $\varphi=\arg(d_z+i d_x)$, the upper eigenvector takes the form $(\cos(\varphi/2),\sin(\varphi/2))^T$, and the lower one is orthogonal to it.
Encircling the linear crossing changes $\varphi$ by $\pm2\pi$, reversing the sign of both eigenvectors and giving a Berry phase of $\pi$ despite vanishing Berry curvature along the loop~\cite{Ahn2019}.
For the acoustic modes above, $\varphi$ changes by $4\pi$, yielding a trivial Berry phase.

\medskip\noindent\textit{Projected angular momentum and the cubic relation.}
At a $PT$-symmetric crossing with $(PT)^2=1$, we choose an orthonormal basis $W=(|w_1\rangle,|w_2\rangle)$ in which $PT$ acts as complex conjugation.
Since the phonon angular momentum (PAM) operator $J_z$ is odd under $PT$~\cite{Coh2023}, its projection $J_{z,\rm eff}=W^\dagger J_zW$ is purely imaginary.
Hermiticity implies $J_{z,\rm eff}\propto\sigma_y$. We choose the relative sign of the basis states so that
\begin{equation}
 J_{z,\rm eff}=\ell_{\max}\sigma_y,\qquad \ell_{\max}=|(J_{z,\rm eff})_{12}|.
 \label{eq:sm-jproj}
\end{equation}

We keep this basis fixed as $PT$ symmetry is broken. For a Hermitian
$D_{\rm eff}=d_0I_2+\mathbf d\cdot\boldsymbol\sigma$ with real
$\mathbf d=(d_x,d_y,d_z)$ and $\Delta=|\mathbf d|$, the PAM and phonon Berry curvature (PBC) of the
branches $\omega_\pm^2=d_0\pm\Delta$ are~\cite{Xiao2010}
\[
 \ell_\pm^z=\pm\ell_{\max}\frac{d_y}{\Delta},\qquad
 \Omega_\pm^z=\mp\frac{\mathbf d\cdot
 (\partial_{k_x}\mathbf d\times\partial_{k_y}\mathbf d)}{2\Delta^3}.
\]
For $d_y\ne0$, define $u=d_x/d_y$ and $v=d_z/d_y$.
Writing $\mathbf d=d_y(u,1,v)$ reduces the triple product to
$-d_y^3\,\partial(u,v)/\partial(k_x,k_y)$. Eliminating $\Delta$ gives
\begin{equation}
 \Omega_\pm^z=\frac{1}{2}\frac{\partial(u,v)}{\partial(k_x,k_y)}
 \left(\frac{\ell_\pm^z}{\ell_{\max}}\right)^3,\qquad \ell_{\max}\ne0.
 \label{eq:sm-jacobian}
\end{equation}
The prefactor is constant if the Jacobian is independent of momentum.

For the four-ion breathing square lattice, we order the displacements as $(1x,1y,\ldots,4x,4y)$.
Then, $J_z=\hbar I_4\otimes\sigma_y=i\hbar R_{\pi/2}$, where
$R_{\pi/2}$ rotates each ionic displacement counterclockwise by $\pi/2$~\cite{ZhangNiu2014}.
Equation~\eqref{eq:sm-jproj} gives $\ell_{\max}=\hbar|\langle w_2|R_{\pi/2}|w_1\rangle|\le\hbar$.
Here, $\sigma_y$ in $J_z$ acts on the $x,y$ components of each ion, whereas $\sigma_y$ in $J_{z,\rm eff}$ acts on the amplitudes of the two modes.

For fixed diagonal bond strength $\eta$, we choose $W$ at the unperturbed crossing $\mathbf k_0$ and write $D\equiv D_{\rm tot}$.
In the Bloch convention of Sec.~S2, $T$ acts by complex conjugation and $P=-\Pi\otimes I_2$ up to an overall phase, where $\Pi$ exchanges $1\leftrightarrow4$ and $2\leftrightarrow3$.
Since $PT$ reverses the inversion-breaking modulation $\delta$ at fixed $\mathbf k$,
\begin{equation}
 D_{\rm eff}=W^\dagger DW,\qquad
 D_{\rm eff}(-\delta)=D_{\rm eff}(\delta)^*.
\end{equation}
Thus, $d_0,d_x,d_z$ are even in $\delta$, whereas $d_y$ is odd.
To leading order in $\mathbf q_0=\mathbf k-\mathbf k_0$ and $\delta$,
\begin{equation}
 \begin{pmatrix}d_x\\ d_z\end{pmatrix}=V\mathbf q_0,\qquad
 V=\left.\begin{pmatrix}
 \partial_{k_x}d_x & \partial_{k_y}d_x\\
 \partial_{k_x}d_z & \partial_{k_y}d_z
 \end{pmatrix}\right|_{\mathbf k=\mathbf k_0,\,\delta=0},\qquad
 d_y=m=\gamma_0\delta .
 \label{eq:sm-V}
\end{equation}
The rows of $V$ are the momentum gradients of $d_x$ and $d_z$ in the fixed
basis $W$, so $\det V=\chi$. Here, $\gamma_0=\partial_\delta d_y(\mathbf k_0,0)$.
We neglect higher-order terms and mixing with the other six bands.
For $\chi\gamma_0\ne0$, the minimum-gap point $\mathbf k_c$ differs from $\mathbf k_0$ by at most $\mathcal O(\delta^2)$, and the splitting in squared frequency is $2|m|$ to leading order.
The Jacobian in Eq.~\eqref{eq:sm-jacobian} is then $\chi/m^2$, which gives
\begin{equation}
 \ell_\pm^z=\pm\ell_{\max}\frac{m}{\Delta},\qquad
 \Omega_\pm^z=\pm\frac{m\chi}{2\Delta^3}
 =\frac{\chi}{2m^2}
 \left(\frac{\ell_\pm^z}{\ell_{\max}}\right)^3,
 \qquad m,\ell_{\max}\ne0.
 \label{eq:sm-cubic-local}
\end{equation}

For $\mathbf q=\mathbf k-\mathbf k_c$ measured from the minimum-gap point $\mathbf k_c$, we have $\Delta^2=m^2+|V\mathbf q|^2$ to this order.
The normalized PAM and PBC magnitudes are
$(1+|V\mathbf q|^2/m^2)^{-1/2}$ and
$(1+|V\mathbf q|^2/m^2)^{-3/2}$, respectively.
Their momentum widths scale as $|m|$ at a fixed fraction of their respective peak heights.

\medskip\noindent\textit{Phonon quantum metric from the PAM peak [Eq.~(5) of the main text].}
Let $|u_0\rangle=|u(\mathbf 0)\rangle$ be an eigenstate with $p(\mathbf 0)=1$, where $p=|\ell^z|/\ell_{\max}$ and $\ell_{\max}>0$.
Then, $|u_0\rangle$ and its orthogonal partner $|u_\perp\rangle$ in the two-mode subspace have opposite eigenvalues of $J_{z,\rm eff}$.
For $c_\perp(\mathbf q)=\langle u_\perp|u(\mathbf q)\rangle$ and as long as $\ell^z$ retains its sign,
\begin{equation}
 p(\mathbf q)=1-2|c_\perp(\mathbf q)|^2
 =2|\langle u_0|u(\mathbf q)\rangle|^2-1.
 \label{eq:sm-pam-overlap}
\end{equation}
Since $c_\perp(\mathbf 0)=0$, differentiating twice with
$\partial_i=\partial/\partial q_i$ gives
\begin{equation}
 -\tfrac14\partial_i\partial_j p(\mathbf 0)
 =\left.\operatorname{Re}[(\partial_i c_\perp)^*\partial_j c_\perp]\right|_{\mathbf q=\mathbf 0}
 =\left.\operatorname{Re}\langle\partial_i u|(I_2-|u_0\rangle\langle u_0|)|\partial_j u\rangle\right|_{\mathbf q=\mathbf 0}
 =g_{ij}(\mathbf 0).
 \label{eq:sm-pam-metric}
\end{equation}
Here, $|u_\perp\rangle\langle u_\perp|=I_2-|u_0\rangle\langle u_0|$.
This result holds for any dispersion provided that the two-mode subspace is fixed and $|\ell^z|$ reaches $\ell_{\max}$ at the peak.

\medskip\noindent\textit{PBC magnitude from the PAM profile [Eq.~(6) of the main text].}
For the linearized two-mode model with constant $m\ne0$,
$p(\mathbf q)=(1+\mathbf q^T V^T V\mathbf q/m^2)^{-1/2}$.
Its Hessian at the origin is $-V^T V/m^2$. Equation~\eqref{eq:sm-pam-metric}
and $\det V=\chi$ therefore give
\begin{equation}
 g(\mathbf 0)=\frac{V^T V}{4m^2},\qquad
 \det g(\mathbf 0)=\frac{(\det V)^2}{16m^4},\qquad
 2\sqrt{\det g(\mathbf 0)}=\frac{|\chi|}{2m^2}.
 \label{eq:sm-metric-scale}
\end{equation}
Substituting this prefactor into the absolute value of Eq.~\eqref{eq:sm-cubic-local}
yields $|\Omega^z(\mathbf q)|=2\sqrt{\det g(\mathbf 0)}\,p^3(\mathbf q)$.
Thus, the metric at the PAM peak sets the magnitude of the prefactor in Eq.~(4) of the main text, and the sign of $\chi$ fixes the relative sign of PAM and PBC.

\medskip\noindent\textit{Linear crossings in three dimensions.}
The two-mode model also applies to three-dimensional crystals.
In a fixed $PT$-real basis, a degeneracy requires $d_x=d_z=0$~\cite{Ahn2019}.
If the gradients $\mathbf v_b=\nabla_{\mathbf k}d_b|_{\mathbf k_0}$ for $b=x,z$ are independent, the degeneracies form a line with a tangent parallel to $\mathbf v_x\times\mathbf v_z$ at $\mathbf k_0$.
The mean squared frequency $d_0$ may vary along this line without changing the eigenvectors.
When weak $PT$ symmetry breaking opens a local gap, let $\mathbf k_c$ be the shifted gap center in the plane through $\mathbf k_0$ normal to the line.
We denote the full three-dimensional momentum displacement by $\mathbf q=\mathbf k-\mathbf k_c$ and its projection onto this plane by $\mathbf q_\perp=\mathbf q-(\mathbf q\cdot\hat{\mathbf t})\hat{\mathbf t}$, where $\hat{\mathbf t}$ is the unit tangent at $\mathbf k_0$.
To leading order, $d_b=\mathbf v_b\cdot\mathbf q=\mathbf v_b\cdot\mathbf q_\perp$ for $b=x,z$ and $d_y=m\ne0$ is locally constant.

For three-component displacements, $J_a$ acts on the displacement $\mathbf u_s$ of each ion as $J_a\mathbf u_s=i\hbar\,\hat{\mathbf e}_a\times\mathbf u_s$.
The argument leading to Eq.~\eqref{eq:sm-jproj} applies to any chosen component with nonzero projection.
Choosing the relative sign of the basis states for this component gives $W^\dagger J_aW=\ell_{a,\max}\sigma_y$ with $\ell_{a,\max}>0$.
The axis $\hat{\mathbf e}_a$ need not be tangent to the line.
Applying the PBC formula for the two-mode model to each cyclic pair of momentum coordinates gives
\[
 \Delta^2=m^2+(\mathbf v_x\cdot\mathbf q)^2+(\mathbf v_z\cdot\mathbf q)^2,\qquad
 \ell_\pm^a=\pm\ell_{a,\max}\frac{m}{\Delta},\qquad
 \boldsymbol\Omega_\pm=\pm\frac{m\,\mathbf v_x\times\mathbf v_z}{2\Delta^3}
 =\frac{\mathbf v_x\times\mathbf v_z}{2m^2}
 \left(\frac{\ell_\pm^a}{\ell_{a,\max}}\right)^3,
\]
where $\boldsymbol\Omega=(\Omega_{yz},\Omega_{zx},\Omega_{xy})$ and $\Omega_{ij}=-2\operatorname{Im}\mathcal Q_{ij}$.
Thus, the curvature vector is tangent to the unperturbed nodal line to this order.

Since $p=|\ell^a|/\ell_{a,\max}=|m|/\Delta$, Eq.~\eqref{eq:sm-pam-metric} gives
\[
 g(\mathbf 0)=\frac{\mathbf v_x\mathbf v_x^T+\mathbf v_z\mathbf v_z^T}{4m^2}.
\]
The metric has rank two because the eigenvectors do not vary along the tangent in the linearized two-mode model.
The PAM peak is therefore a ridge in three dimensions.
In the normal plane, the restricted $2\times2$ metric $g_\perp$ has $\det g_\perp(\mathbf 0)=|\mathbf v_x\times\mathbf v_z|^2/(16m^4)$.
Equations (6) and (7) of the main text apply to this cross section,
\[
 |\boldsymbol\Omega(\mathbf q_\perp)|=2\sqrt{\det g_\perp(\mathbf 0)}\,p^3(\mathbf q_\perp),
 \qquad A_{1/2}^{\perp}|\boldsymbol\Omega(\mathbf 0)|=3\pi/2 ,
\]
where $A_{1/2}^{\perp}$ is the area enclosed by $p=1/2$ in the normal plane.
On an oblique plane transverse to the line, the corresponding area and metric determine the magnitude of the curvature component normal to that plane.

\section{Breathing square lattice model and force constants}
\label{sec:sm1}

The ions have mass $M$ and positions $\boldsymbol\tau_1=(0,0)$, $\boldsymbol\tau_2=(a,0)$, $\boldsymbol\tau_3=(0,a)$, and $\boldsymbol\tau_4=(a,a)$ in a cell of period $2a$. We use $a=M=\hbar=\kappa_0=1$, with $\kappa_0=\kappa_{L,1}(0)$ and $\omega_0=\sqrt{\kappa_0/M}$. We express $D$ and $m$ in units of $\omega_0^2$, $\chi$ in $\omega_0^4a^2$, PAM in $\hbar$, and both the phonon quantum metric (PQM) and PBC in $a^2$.
Bond $b=(i,j,\mathbf R_b)$ joins ion $i$ to ion $j$ in the cell translated by $\mathbf R_b$. With $\mathbf r_b=\mathbf R_b+\boldsymbol\tau_j-\boldsymbol\tau_i$ and $\hat{\mathbf r}_b=\mathbf r_b/|\mathbf r_b|$, its nonzero blocks are
\begin{equation}
 \begin{aligned}
 K_b&=\frac{\kappa_{T,b}I_2+
 (\kappa_{L,b}-\kappa_{T,b})\hat{\mathbf r}_b\hat{\mathbf r}_b^T}{M},\\
 (\Delta_bD)_{ii}&=(\Delta_bD)_{jj}=K_b,\qquad
 (\Delta_bD)_{ij}=(\Delta_bD)_{ji}^\dagger
 =-K_be^{i\mathbf k\cdot\mathbf r_b}.
 \end{aligned}
 \label{eq:sm-bloch}
\end{equation}
We retain the intracell phases when differentiating~\cite{SimonRudner2020}. Summing these blocks over nearest-neighbor (NN) and diagonal next-nearest-neighbor (NNN) bonds gives $D_{\rm NN}$ and $D_{\rm NNN}$, with $D=D_{\rm NN}+\eta D_{\rm NNN}$. For NN bond families $f=1,\ldots,4$ in Table~\ref{tab:sm-bonds},
\begin{equation}
 \kappa_{\nu,f}(\delta)=\kappa_{\nu,f}(0)(1+\alpha_f\delta),\qquad
 \kappa'_{\nu,f}(\delta)=\kappa'_{\nu,f}(0)(1+\alpha_f\delta/2),
 \label{eq:sm-modulation}
\end{equation}
where $\nu=L,T$ denotes the longitudinal or transverse component and $\boldsymbol\alpha=(1,1,-1,-1)$.
The NNN bonds are independent of $\delta$. Translational symmetry protects the two acoustic zero modes at $\Gamma$.

\par\medskip\noindent
\begin{minipage}{\linewidth}
\centering
\captionof{table}{\label{tab:sm-bonds}Bond geometry and reference
longitudinal force constants in units of $\kappa_0$.
Each family has an intracell bond ($\mathbf R_b=0$, unprimed)
and the listed intercell bonds (primed).
All transverse force constants are $0.30$ times their longitudinal counterparts.}
\begin{tabular}{cclcc}
\toprule
Family & $(i,j)$ & Intercell shifts $\mathbf R_b/a$ & $\kappa_L$ & $\kappa'_L$\\
\midrule
1 & $(1,2)$ & $(-2,0)$ & 1.00 & 1.20\\
2 & $(2,4)$ & $(0,-2)$ & 1.10 & 1.30\\
3 & $(3,4)$ & $(-2,0)$ & 1.00 & 1.20\\
4 & $(1,3)$ & $(0,-2)$ & 1.10 & 1.30\\
5 & $(1,4)$ & $(-2,-2),\,(-2,0),\,(0,-2)$ & 0.65 & 0.75\\
6 & $(2,3)$ & $(2,-2),\,(2,0),\,(0,-2)$ & 0.70 & 0.85\\
\bottomrule
\end{tabular}
\end{minipage}\par\medskip

\section{Numerical evaluation and local scaling}
\label{sec:sm4}
\label{sec:sm-survey}
\label{sec:sm-eta}
\label{sec:sm-delta}

For the normalized eigenvectors $|u_n\rangle$ of $D$ and
eigenvalues $\lambda_n=\omega_n^2$, the PAM and PBC are~\cite{ZhangNiu2014,Xiao2010}
\begin{equation}
 \begin{aligned}
 \ell_n^z&=2\hbar\sum_s\operatorname{Im}(u_{n,sx}^*u_{n,sy}),\\
 \Omega_n^z&=-2\operatorname{Im}\sum_{r\ne n}
 \frac{\langle u_n|\partial_{k_x}D|u_r\rangle
       \langle u_r|\partial_{k_y}D|u_n\rangle}
      {(\lambda_n-\lambda_r)^2}.
 \end{aligned}
 \label{eq:sm-kubo}
\end{equation}
We differentiate Eq.~\eqref{eq:sm-bloch} analytically and order the bands by $\lambda_n$.
At $\eta=0$, we treat the $x$ and $y$ blocks separately. Figure~\ref{fig:sm-band6} shows the results for band 6 corresponding to Fig.~2 of the main text.
Throughout, gaps refer to differences in squared frequency.

At $(\eta,\delta)=(1,0)$, we minimize the gaps between adjacent bands starting from grids with $51$, $101$, $201$, and $301$ points per axis.
We retain finite-frequency crossings with residual gaps $\leq10^{-10}\omega_0^2$, $|\chi|\geq10^{-8}\omega_0^4a^2$, and $|\gamma_0|\geq10^{-8}\omega_0^2$.
The threshold on $|\chi|$ selects crossings with independent gradients of $d_x$ and $d_z$, while the threshold on $|\gamma_0|$ selects those that develop a gap to first order in $\delta$.
Counting each time-reversed pair once gives 18 such crossings [Fig.~3(c) of the main text and Figs.~\ref{fig:sm-weak-delta} and~\ref{fig:sm-locations}].

We fix $W$, $V$ [Eq.~\eqref{eq:sm-V}], $\ell_{\max}$, and $\chi$ at each
unperturbed crossing. For each $\delta$, we find the minimum-gap point
$\mathbf k_c$ of the square lattice model and evaluate $m=d_y(\mathbf k_c,\delta)$
in the projected matrix. With $\mathbf q=\mathbf k-\mathbf k_c$, we use the
rectangular patch $|q_i|\leq R|m|\|(V^{-1})_{i,:}\|_2$, where $(V^{-1})_{i,:}$ is row $i$ of $V^{-1}$. Using the PAM and PBC of the square lattice model together with these projected parameters, we define
\begin{equation}
 \epsilon_n=
 \frac{\|\Omega_n^z-\frac{\chi}{2m^2}
                 (\ell_n^z/\ell_{\max})^3\|_2}
      {\|\Omega_n^z\|_2},
 \qquad
 \epsilon=\max(\epsilon_n,\epsilon_{n+1}).
 \label{eq:sm-error}
\end{equation}
We use $L^2$ norms with $R=4$.
On an $81\times81$ grid, we divide the gap to the nearest band outside the pair by the splitting within the pair and find the minimum of this ratio.
We report this minimum $Q$ in Table~\ref{tab:sm-crossing-parameters} and retain all crossings regardless of $Q$.

\par\medskip\noindent
\begin{minipage}{\linewidth}
\centering
\captionof{table}{Representative crossing parameters at
$\eta=1$, $\delta=10^{-3}$ and $R=4$.}
\label{tab:sm-crossing-parameters}
\setlength{\tabcolsep}{4pt}
\begin{tabular}{lccc}
\toprule
Quantity & C13 (5--6) & C16 (7--8) & C18 (6--7)\\
\midrule
$a\mathbf k_0$ & $(-0.00287998,\,0.59393234)$ & $(-1.13533306,\,1.14560727)$ & $(0.88729777,\,1.01139440)$\\
$a\mathbf k_c$ & $(-0.00288035,\,0.59393237)$ & $(-1.13511035,\,1.14567929)$ & $(0.88728297,\,1.01141069)$\\
$\ell_{\max}/\hbar$ & $0.9955$ & $0.09277$ & $0.07802$\\
$m/\omega_0^2$ & $4.586\times10^{-5}$ & $-5.000\times10^{-4}$ & $-2.155\times10^{-3}$\\
$\chi/(\omega_0^4a^2)$ & $0.2702$ & $-0.05698$ & $0.4951$\\
$Q$ & $1.29\times10^3$ & $46.93$ & $2.224$\\
$\epsilon$ (\%) & $0.10$ & $17.77$ & $13.60$\\
\bottomrule
\end{tabular}
\end{minipage}\par\medskip

At C13 ($\eta=1$, $\delta=10^{-3}$), the Berry phase per unit area of a counterclockwise square loop of side $7.75\times10^{-7}/a$ centered at $\mathbf k_c$~\cite{FukuiHatsugaiSuzuki2005} agrees with Eq.~\eqref{eq:sm-kubo} for bands 5 and 6 within a relative error of $2.0\times10^{-5}$.
Holding this momentum and $\delta$ fixed, we track both modes using eigenstate overlaps~\cite{LuSrivastava2018} down to $\eta=0$, where $\ell_5^z=0$ and $\Omega_5^z=7.15\times10^{-5}a^2$.

For band 5 at C13 ($\eta=1$), reducing $\delta$ from $10^{-3}$ to $10^{-4}$ increases the PBC magnitude at the PAM peak from $6.4\times10^7a^2$ to $6.4\times10^9a^2$, while the peak PAM magnitude stays near $0.996\hbar$.
Both PAM and PBC change sign under $\delta\mapsto-\delta$.

\section{Reconstruction from PAM under weak inversion breaking}
\label{sec:sm-weak-delta}

To reconstruct the PBC magnitude from PAM alone, we measure $\mathbf q$ from the peak $\mathbf k_{p,n}$ of $|\ell_n^z|$ and set $\tilde p=|\ell_n^z|/|\ell_n^z|_{\rm peak}$.
By construction, $\tilde p(\mathbf 0)=1$ even when the peak differs from $\ell_{\max}$.
For example, at C18 ($\eta=1$, $\delta=10^{-3}$), the peak of $|\ell_6^z|$ is $0.07980\hbar$, slightly above $\ell_{\max}=0.07802\hbar$ for the fixed two-mode subspace.
The bound applies only within that subspace. Figure~3(c) of the main text tests how accurately the second derivatives of $\tilde p$ reproduce the PQM of the lattice eigenstates.
We obtain two estimates of the PQM by extrapolating centered finite differences at this peak,
\[
 \tilde p^{-2}\simeq 1+4\mathbf q^T g^{\rm PAM}\mathbf q,\qquad
 1-|\langle u_n(\mathbf 0)|u_n(\mathbf q)\rangle|^2
 \simeq\mathbf q^T g^{\rm overlap}\mathbf q.
\]
Since $\nabla\tilde p(\mathbf 0)=0$, the first expansion gives
$g^{\rm PAM}_{ij}=-\partial_i\partial_j\tilde p(\mathbf 0)/4$.
For the ordered PQM eigenvalues in Fig.~3(c) of the main text, the largest relative difference $|g_i^{\rm PAM}/g_i^{\rm overlap}-1|$ is $3.05\%$ for $g_1$ of band 6 at C18 ($\eta=1$, $\delta=10^{-3}$).
Equation~(6) of the main text predicts a PBC magnitude $B_n$ with relative error $\epsilon_n^{\rm PAM}$,
\[
 B_n=2\sqrt{\det g^{\rm PAM}}\,\tilde p^3,\qquad
 \epsilon_n^{\rm PAM}=\frac{\big\|B_n-|\Omega_n^z|\big\|_2}{\|\Omega_n^z\|_2}.
\]
We use $|q_i|\leq R\sqrt{[(4g^{\rm PAM})^{-1}]_{ii}}$ with $R=4$.
In the linearized two-mode model, $(4g)^{-1}=m^2V^{-1}(V^{-1})^T$ by Eq.~\eqref{eq:sm-metric-scale}. The two patches then coincide, but their centers and widths can differ in the square lattice model.
Figure~\ref{fig:sm-weak-delta} compares the relative errors in the signed PBC from projection [Eq.~\eqref{eq:sm-error}] and the PBC magnitude reconstructed from PAM.
We evaluate both errors using $80\times80$ Gauss--Legendre nodes, including the Jacobian of a hyperbolic-sine substitution in $q_y$.
Increasing the order from 40 to 80 changes each error by less than $0.01\%$ of its value.
We retain all seven other bands in Eq.~\eqref{eq:sm-kubo}, checking that the gaps exceed $10^{-12}\omega_0^2+10^{-10}\max_j|\lambda_j|$ for projection and $10^{-12}\omega_0^2$ for reconstruction.

At $\eta=1$, both errors decrease approximately linearly with $|\delta|$ [Fig.~\ref{fig:sm-weak-delta}].
As $\delta$ decreases through $10^{-3},3\times10^{-4},10^{-4},3\times10^{-5},10^{-5}$, the number of crossings with $Q\geq10$ rises from 15 to 18.
The largest errors occur at C16, falling from $17.77\%$ for projection and $17.64\%$ for reconstruction to about $0.18\%$ each.

\par\medskip\noindent
\begin{minipage}{\linewidth}
 \centering
 \includegraphics[width=.61\linewidth]{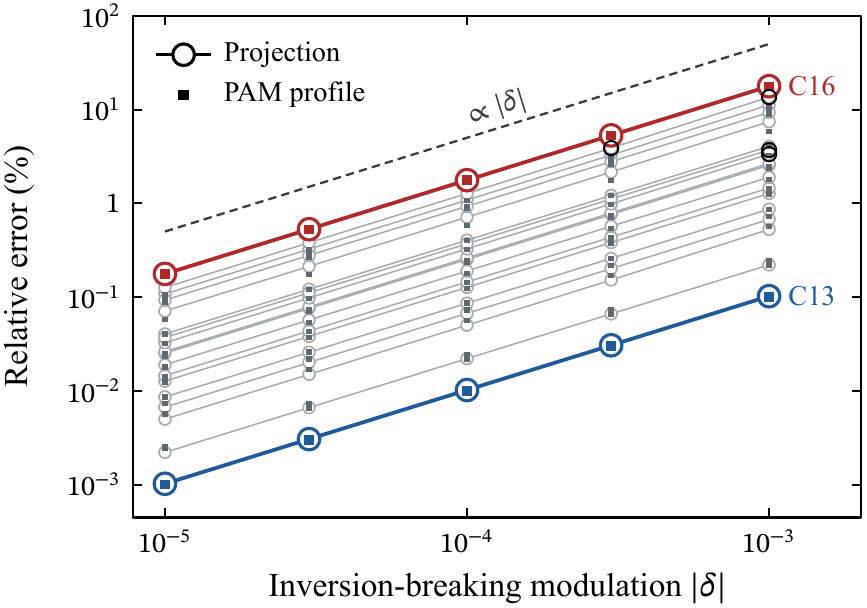}
 \captionof{figure}{Relative errors in the PBC for all 18 crossings at $\eta=1$ and $R=4$.
 Open circles show the error in the signed PBC from the two-mode projection [Eq.~\eqref{eq:sm-error}]. Filled squares show the error in the PBC magnitude reconstructed from PAM. Each symbol gives the larger error of the two bands. Blue and red highlight C13 and C16, respectively. Gray denotes the other crossings. Black outlines mark projection results with $Q<10$. The dashed line is proportional to $|\delta|$.}
 \label{fig:sm-weak-delta}
\end{minipage}\par\medskip

\noindent\makebox[\linewidth][c]{%
  \begin{minipage}{.73\linewidth}
    \centering
    \includegraphics[width=\linewidth]{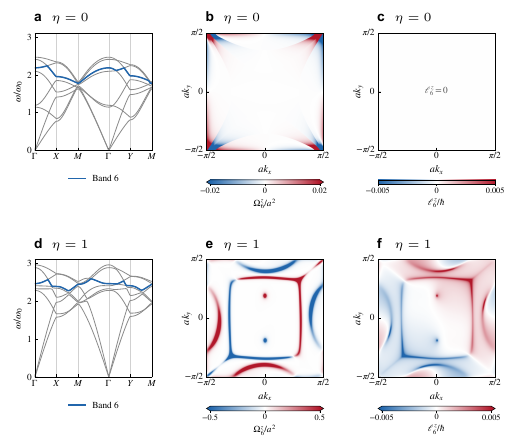}\par
    \captionof{figure}{Phonon dispersions and momentum maps for band 6 at $\delta=10^{-3}$ with $\eta=0$ (a--c) and $\eta=1$ (d--f). Band 6 is highlighted in blue in (a,d). Panels (b,e) show its PBC and (c,f) its PAM, with the same color scales as in Fig.~2 of the main text.}
    \label{fig:sm-band6}
  \end{minipage}}\par

\section{Crossing locations and half-maximum areas}
\label{sec:sm-crossings}

Figure~\ref{fig:sm-locations} and Table~\ref{tab:sm-locations} give the unperturbed momenta $\mathbf k_0$ of the 18 crossings identified in Sec.~S3.

\par\medskip\noindent
\begin{minipage}{\linewidth}
 \centering
 \includegraphics[width=.93\linewidth]{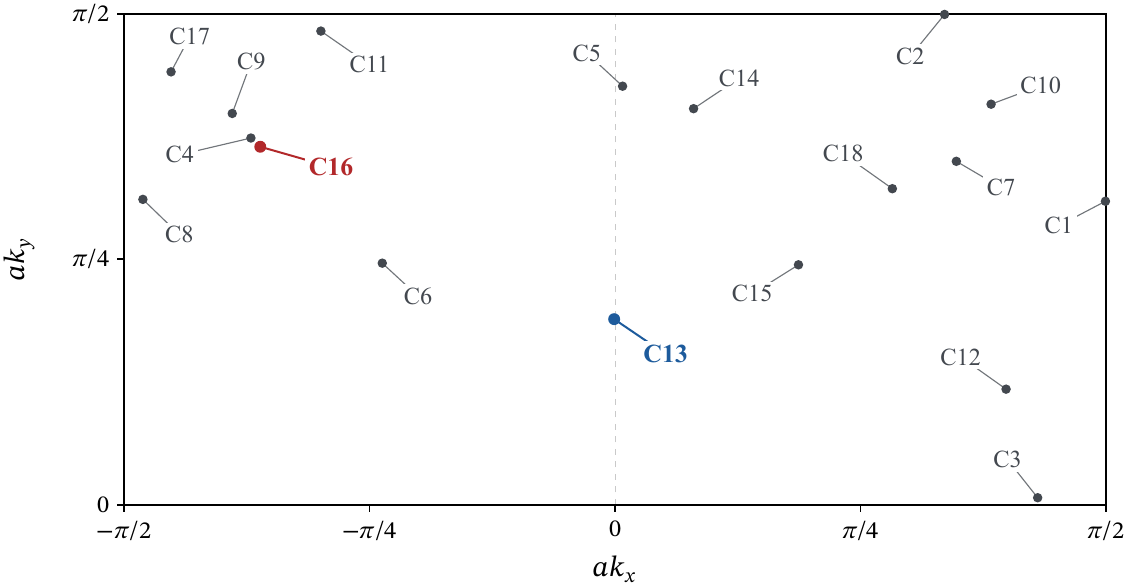}
 \captionof{figure}{Crossing momenta at $\eta=1$ and $\delta=0$. Each point in the upper half of the Brillouin zone represents a time-reversed pair $\pm\mathbf k_0$.
 C13 (blue, bands 5 and 6) is marked in Fig.~2(e,f) and examined in Fig.~3 of the main text.
 C16 (red, bands 7 and 8) has the largest errors in Fig.~\ref{fig:sm-weak-delta}.}
 \label{fig:sm-locations}
\end{minipage}\par\smallskip

\noindent\begin{minipage}{\linewidth}
\centering
\captionof{table}{Band pairs and dimensionless coordinates of the crossings in
Fig.~\ref{fig:sm-locations}. The lattice constant of the four-ion unit cell is $2a$.}
\label{tab:sm-locations}
\setlength{\tabcolsep}{4pt}
\begin{tabular}{lcrr@{\hspace{23pt}}lcrr}
\toprule
ID & Bands & $ak_{0x}$ & $ak_{0y}$ & ID & Bands & $ak_{0x}$ & $ak_{0y}$\\
\cmidrule{1-4}\cmidrule{5-8}
C1 & 1--2 & $1.56921641$ & $0.97123641$ & C10 & 4--5 & $1.20328005$ & $1.28177940$\\
C2 & 1--2 & $1.05434059$ & $1.56899682$ & C11 & 4--5 & $-0.94131507$ & $1.51576225$\\
C3 & 2--3 & $1.35230631$ & $0.02249562$ & C12 & 5--6 & $1.25118823$ & $0.36992270$\\
C4 & 2--3 & $-1.16526244$ & $1.17354651$ & C13 & 5--6 & $-0.00287998$ & $0.59393234$\\
C5 & 2--3 & $0.02405465$ & $1.33937432$ & C14 & 5--6 & $0.25115728$ & $1.26746959$\\
C6 & 3--4 & $-0.74492477$ & $0.77312053$ & C15 & 7--8 & $0.58690727$ & $0.76787439$\\
C7 & 3--4 & $1.09207532$ & $1.09899211$ & C16 & 7--8 & $-1.13533306$ & $1.14560727$\\
C8 & 4--5 & $-1.51094717$ & $0.97722804$ & C17 & 7--8 & $-1.42083618$ & $1.38529872$\\
C9 & 4--5 & $-1.22499614$ & $1.25212348$ & C18 & 6--7 & $0.88729777$ & $1.01139440$\\
\bottomrule
\end{tabular}
\end{minipage}\par

\medskip\noindent\textit{Half-maximum area.}
By Eq.~\eqref{eq:sm-metric-scale}, $p^{-2}=1+4\mathbf q^T g(\mathbf 0)\mathbf q$ in the linearized two-mode model. The ellipse $p=1/2$ has semiaxes $\sqrt{3/(4g_i)}$ for the two eigenvalues $g_i$ of $g(\mathbf 0)$. Thus,
\[
 A_{1/2}=\frac{3\pi}{4\sqrt{\det g(\mathbf 0)}},\qquad
 A_{1/2}|\Omega^z(\mathbf 0)|=\frac{3\pi}{2}.
\]
For the square lattice model at $\eta=1$, we trace $\tilde p=1/2$ on $161\times161$ grids and evaluate $|\Omega_n^z|$ at $\mathbf k_{p,n}$ using Eq.~\eqref{eq:sm-kubo}.
At $\delta=10^{-3}$, the products are $4.713$ and $4.712$ for bands 5 and 6 at C13 and $4.897$ and $4.863$ for bands 7 and 8 at C16.
At $\delta=10^{-5}$, all four agree with $3\pi/2$ to within $0.03\%$ on these grids.

\medskip\noindent\textit{Berry phase.}
For $m\ne0$, the Berry phase along the counterclockwise ellipse $C$ at $p=p_c$ equals the enclosed PBC flux~\cite{Xiao2010}.
Integrating Eq.~\eqref{eq:sm-cubic-local} with $s=|V\mathbf q|/|m|$ gives
\[
 \gamma_\pm(C)=\pm\pi\,\mathrm{sgn}(m\chi)\int_0^{\sqrt{p_c^{-2}-1}}\frac{s\,ds}{(1+s^2)^{3/2}}
 =\pm\pi\,\mathrm{sgn}(m\chi)(1-p_c)\pmod{2\pi}.
\]
At half height, $|\gamma_\pm|=\pi/2$. Equation~(7) gives $3\pi/2$ because it uses the peak PBC magnitude throughout the ellipse.

\ifPAMCombined
  \clearpage
\else
  \end{NoHyper}
\fi

\fi
\end{document}